\documentclass[11pt]{article}

\usepackage[T1]{fontenc}
\usepackage[utf8]{inputenc}
\usepackage{lmodern}
\usepackage[a4paper,margin=2.5cm]{geometry}
\usepackage{microtype}
\usepackage{amsmath,amssymb,amsthm}
\usepackage{graphicx}
\usepackage{booktabs,tabularx,array}
\usepackage{enumitem}
\usepackage{xcolor}
\usepackage{caption,subcaption}
\usepackage{listings}
\usepackage{authblk}
\usepackage[numbers,sort&compress]{natbib}
\usepackage{tikz}
\usetikzlibrary{arrows.meta,positioning,fit,backgrounds,calc}
\usepackage{pgfplots}
\usepgfplotslibrary{groupplots}
\pgfplotsset{compat=1.16}
\usepackage[colorlinks=true,linkcolor=blue!50!black,citecolor=blue!50!black,urlcolor=blue!50!black]{hyperref}
\usepackage[capitalise,noabbrev]{cleveref}

\setlist{nosep,leftmargin=1.5em}

\newtheorem{proposition}{Proposition}

\newcommand{\fillin}[1]{\textcolor{red}{[#1]}}

\newcommand{\IS}{\textsc{Interconnect Studio}}
\newcommand{\isfig}{\texttt{isfig}}
\newcommand{\CQ}{\mathrm{CQ}}
\newcommand{\FQ}{\mathrm{FQ}}
\newcommand{\MQ}{\mathrm{MQ}}
\newcommand{\LTQ}{\mathrm{LTQ}}
\newcommand{\AQ}{\mathrm{AQ}}

\lstdefinelanguage{js}{
  morekeywords={var,function,return,const,require,for,if,else,new},
  morecomment=[l]{//},
  morestring=[b]',
  morestring=[b]"
}
\title{\textbf{Interconnect Studio}: A Unified Framework for Constructing,\\
Analysing, Stress-Testing and Publishing\\ Interconnection Networks}

\author{\fillin{Aymen Takie Eddine SELMI}}
\affil{\fillin{RLP Laboratory, Biskra, Algeria}\\ 
\fillin{University of Batna, Batna, Algeria}\\ 
\texttt{\fillin{aymentakieeddine.selmi@univ-batna.dz}}}

\author{\fillin{Mohamed Faouzi ZERARKA}}
\affil{\fillin{RLP Laboratory, Biskra, Algeria}\\ \texttt{\fillin{faouzi.zerarka@univ-biskra.dz }}}

\date{}

\begin{document}
\maketitle

\begin{abstract}
\noindent
Research on interconnection networks for parallel computers, data centres and networks-on-chip repeatedly follows the same chain of work: build a topology, compute its structural parameters, test claimed properties on small instances, study its behaviour under faults, try routing algorithms, and finally draw figures and tabulate comparisons. These steps are often carried out with separate tools and one-off scripts, which makes results harder to reproduce and lets figures drift away from the numbers they illustrate. This paper describes \IS{}, a framework that covers the whole chain with a single engine, usable as a self-contained web page, as a Node.js library and from the command line. It provides 34 built-in network families and several ways to define new ones; structural, fault-tolerance, embedding, routing and simulation analyses, including Eulerian circuits and minimum trail decompositions under faults; witnesses that are checked before they are reported; answers explicitly labelled as exact, bounded or unknown; and publication-oriented vector figures and \LaTeX{} tables generated from a declarative description. We describe its architecture and main algorithms, check its output through 476 comparisons with closed-form values, an independent brute-force program, exhaustive spanning-tree checks and exhaustive search for trail decompositions, and illustrate it with a case study on hypercube variants. All figures of networks in this paper were produced with the framework itself.
\end{abstract}


\section{Introduction}
\label{sec:intro}

The interconnection network determines much of the latency, throughput, cost and fault tolerance of a parallel system. Decades of work have produced a large family of candidate topologies: the hypercube~\cite{saad1988topological} and its many variants~\cite{elamawy1991folded,efe1992crossed,cull1995mobius,yang2005ltq,choudum2002augmented}, Cayley graphs such as the star and pancake graphs~\cite{akers1989group}, meshes and tori~\cite{dally1990kary}, constant-degree networks such as cube-connected cycles~\cite{preparata1981ccc}, and the hierarchical topologies used today in clusters and data centres~\cite{alfares2008fattree,kim2008dragonfly}.

Studying such a network involves more than computing its diameter. A typical paper on a new or modified topology draws small instances, reports degree, diameter, connectivity and bisection width, shows that paths, cycles or spanning trees can be embedded, discusses what happens when nodes or links fail, proposes a routing scheme, and compares the result with related networks. Checking each of these by hand, or with a new script for every question, is slow and error-prone. In particular, a drawing made in a general-purpose editor is not connected to the graph that was analysed.

\IS{} was built to close this gap. Its guiding idea is that the network on screen, the network being analysed, the network in the figure and the network in the table are the same object, processed by the same code. The contributions described in this paper are:

\begin{itemize}
  \item an architecture in which one user-interface-free engine serves an interactive web application, a Node.js library and a batch command (\cref{sec:arch});
  \item a network library of 34 families, extensible through edge lists, a safe neighbour-rule language, plug-ins and standard graph file formats (\cref{sec:library});
  \item an analysis toolbox whose answers distinguish proofs, witnesses, bounds and unfinished searches, including a symmetry-based reduction for exhaustive fault analysis (\cref{sec:analysis,sec:comm});
  \item exact construction of Eulerian circuits and minimum trail decompositions, with faults, including circuits that run lap by lap over Hamiltonian cycles (\cref{sec:euler});
  \item explanatory and diagnostic ``insight'' views of a network, including failure and attack curves (\cref{sec:insight});
  \item a reproducible publication pipeline from a JSON description to figures and tables (\cref{sec:publish});
  \item an evaluation of correctness, research usefulness and running time (\cref{sec:eval}), with the limitations stated in \cref{sec:limits}.
\end{itemize}

\section{Background and related work}
\label{sec:background}

\subsection{Terminology}

A network is modelled as a simple undirected graph $G=(V,E)$ with $N=|V|$ processors or switches and $|E|$ links. Its \emph{diameter} $D(G)$ is the largest distance between two vertices, its \emph{cost} is the product of the maximum degree and the diameter, its (vertex) \emph{connectivity} $\kappa(G)$ is the minimum number of vertices whose removal disconnects it or leaves a single vertex, and its \emph{bisection width} is the minimum number of links joining two halves whose sizes differ by at most one. The \emph{fault diameter}~\cite{krishnamoorthy1987fault} is
\[
  D_f(G)=\max_{F\subseteq V,\;|F|\le \kappa(G)-1} D(G-F),
\]
and the \emph{wide diameter} is the smallest $\ell$ such that every pair of vertices is joined by $\kappa(G)$ internally disjoint paths of length at most~$\ell$. A \emph{trail} is a walk that repeats no link, and an \emph{Eulerian circuit} is a closed trail that contains every link. A graph is \emph{pancyclic} if it contains cycles of every length from 3 to $N$, and a bipartite graph is \emph{bipancyclic} if it contains cycles of every even length from 4 to $N$. It is \emph{Hamiltonian-connected} if every two vertices are joined by a Hamiltonian path, and a bipartite graph is \emph{Hamiltonian-laceable} if this holds for every two vertices of different colour. Spanning trees rooted at $r$ are \emph{independent}~\cite{itai1988multitree} if, for every vertex $v\neq r$, their paths from $v$ to $r$ are internally disjoint.

\subsection{Related tools}

General graph libraries such as NetworkX~\cite{hagberg2008networkx} and SageMath~\cite{sagemath} offer a broad range of graph algorithms and are programmable in Python. Graphviz~\cite{ellson2002graphviz} and Gephi~\cite{bastian2009gephi} address drawing and visual exploration of general graphs. NetWires~\cite{dietz_netwires} is a web tool that draws the wiring of cluster networks and exports Graphviz code. For large-scale topology studies, EvalNet~\cite{besta2021evalnet} provides generation and analysis of very large interconnects, and TopoBench~\cite{jyothi2016topobench} measures throughput across topologies. Detailed performance questions are the domain of simulators such as BookSim~\cite{jiang2013booksim}, which is cycle-accurate at router level, and SimGrid~\cite{casanova2014simgrid}, which simulates distributed applications and platforms.

\IS{} is aimed at a different regime: networks of at most a few thousand vertices, of the kind analysed in structural studies of topologies, where the researcher wants explicit witnesses, fault experiments and camera-ready figures in one place. It is not intended to replace cycle-accurate simulators or tools for extreme-scale analysis, and it can export graphs to external software (GraphML, DOT, Matrix Market, SageMath and NetworkX) when those are more appropriate.

\section{Design and architecture}
\label{sec:arch}

\subsection{Principles}

\begin{enumerate}[label=\textbf{P\arabic*}]
  \item \textbf{One engine.} All front ends call the same graph code, so a number printed in a table comes from the same implementation as the picture next to it.
  \item \textbf{Check the witness.} Paths and cycles found by search, edge-disjoint cycle sets and independent spanning trees are passed through separate verification routines before they are reported.
  \item \textbf{Say what is known.} Searches distinguish \emph{found} (with a witness), \emph{none} (the search space was exhausted) and \emph{unknown} (the budget ran out). Numerical parameters are marked as exact or as upper or lower bounds.
  \item \textbf{Reproducible output.} A batch figure is built from a fresh state, random faults are generated from a seed, and an unknown setting is an error rather than a silently different picture.
  \item \textbf{No infrastructure.} The application is one HTML file that needs no server and no installation; computation is local.
\end{enumerate}

\subsection{Components}

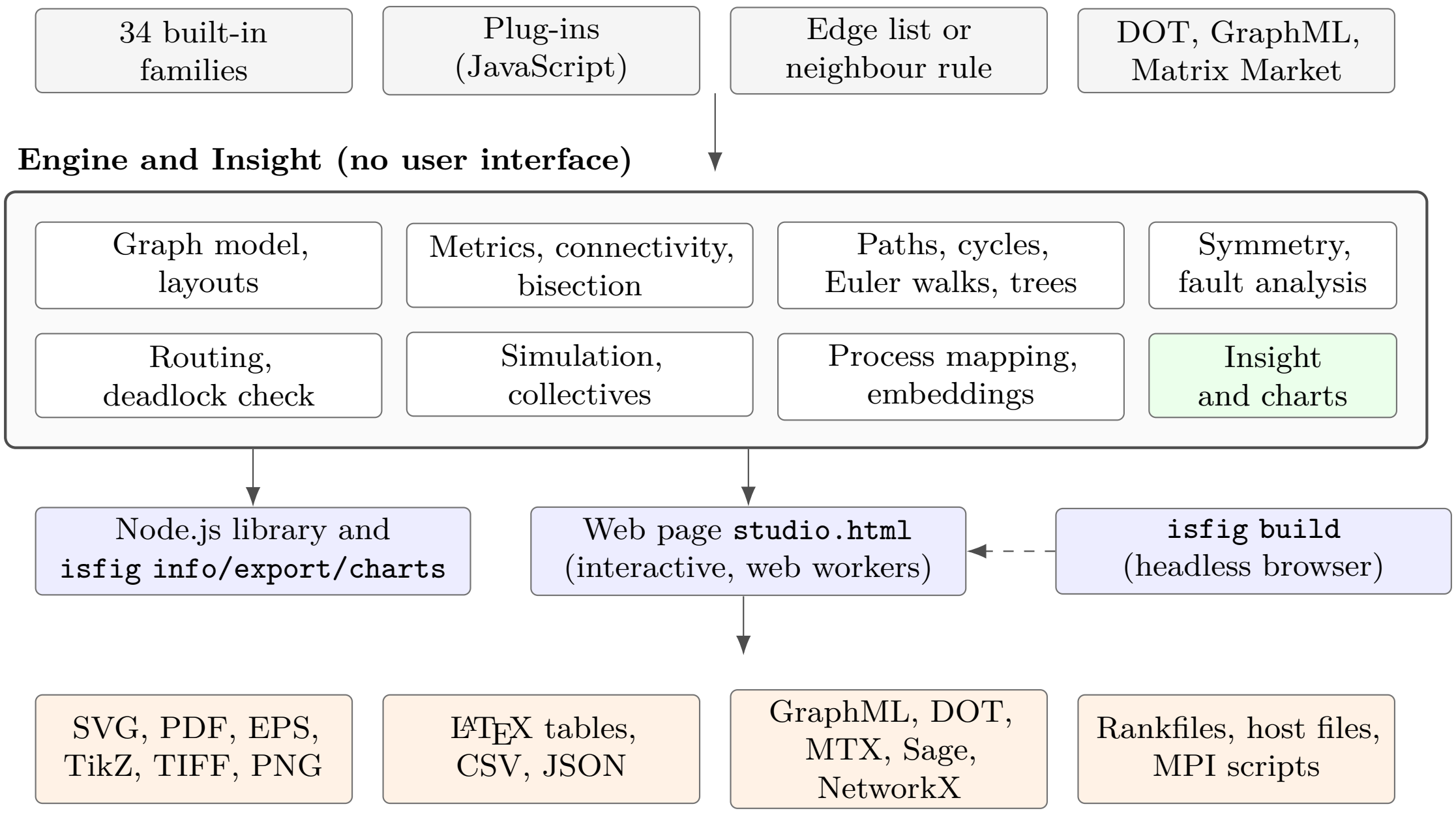
\begin{figure}[t]
\centering
\begin{tikzpicture}[
  font=\footnotesize,
  box/.style={draw=black!55,rounded corners=2pt,align=center,minimum height=8.5mm,inner sep=3pt},
  inp/.style={box,fill=black!4,text width=30mm},
  mod/.style={box,fill=white,text width=33mm},
  front/.style={box,fill=blue!7,text width=42mm},
  outbox/.style={box,fill=orange!10,text width=30mm,minimum height=11mm},
  arr/.style={-{Latex[length=2mm]},draw=black!70}
]
\node[inp] (i1) {34 built-in\\ families};
\node[inp,right=3mm of i1] (i2) {Plug-ins\\ (JavaScript)};
\node[inp,right=3mm of i2] (i3) {Edge list or\\ neighbour rule};
\node[inp,right=3mm of i3] (i4) {DOT, GraphML,\\ Matrix Market};

\node[mod,below=13mm of i1.south west,anchor=north west] (m1) {Graph model,\\ layouts};
\node[mod,right=2.4mm of m1] (m2) {Metrics, connectivity,\\ bisection};
\node[mod,right=2.4mm of m2] (m3) {Paths, cycles,\\ Euler walks, trees};
\node[mod,right=2.4mm of m3,text width=23mm] (m4) {Symmetry,\\ fault analysis};
\node[mod,below=2.4mm of m1] (m5) {Routing,\\ deadlock check};
\node[mod,below=2.4mm of m2] (m6) {Simulation,\\ collectives};
\node[mod,below=2.4mm of m3] (m7) {Process mapping,\\ embeddings};
\node[mod,below=2.4mm of m4,text width=23mm,fill=green!8] (m8) {Insight\\ and charts};
\begin{scope}[on background layer]
\node[draw=black!70,thick,rounded corners=3pt,fill=black!2,fit=(m1)(m4)(m5)(m8),inner sep=3mm,label={[anchor=south west,font=\footnotesize\bfseries]north west:Engine and Insight (no user interface)}] (eng) {};
\end{scope}

\node[front,below=9mm of m5.south west,anchor=north west] (f1) {Node.js library and\\ \isfig{} \texttt{info/export/charts}};
\node[front,right=6mm of f1] (f2) {Web page \texttt{studio.html}\\ (interactive, web workers)};
\node[front,right=9mm of f2,text width=38mm] (f3) {\isfig{} \texttt{build}\\ (headless browser)};

\node[outbox,below=28mm of m5.south west,anchor=north west] (o1) {SVG, PDF, EPS,\\ TikZ, TIFF, PNG};
\node[outbox,right=3mm of o1] (o2) {\LaTeX{} tables,\\ CSV, JSON};
\node[outbox,right=3mm of o2] (o3) {GraphML, DOT,\\ MTX, Sage, NetworkX};
\node[outbox,right=3mm of o3] (o4) {Rankfiles, host files,\\ MPI scripts};

\node[fit=(f1)(f3),inner sep=0pt] (fronts) {};
\draw[arr] ($(i1.south)!0.5!(i4.south)$) -- ($(i1.south)!0.5!(i4.south)+(0,-8mm)$);
\draw[arr] (f1.north |- eng.south) -- (f1.north);
\draw[arr] (f2.north |- eng.south) -- (f2.north);
\draw[arr,dashed] (f3.west) -- (f2.east);
\draw[arr] (fronts.south) -- ($(fronts.south)+(0,-6mm)$);
\end{tikzpicture}
\caption{Organisation of \IS{}. All front ends use the same engine. The dashed arrow indicates that \isfig{}~\texttt{build} drives the web page rather than re-implementing it. Outputs are grouped by kind; not every front end writes every format.}
\label{fig:arch}
\end{figure}

\begin{figure}[t]
\centering
\includegraphics[width=\linewidth]{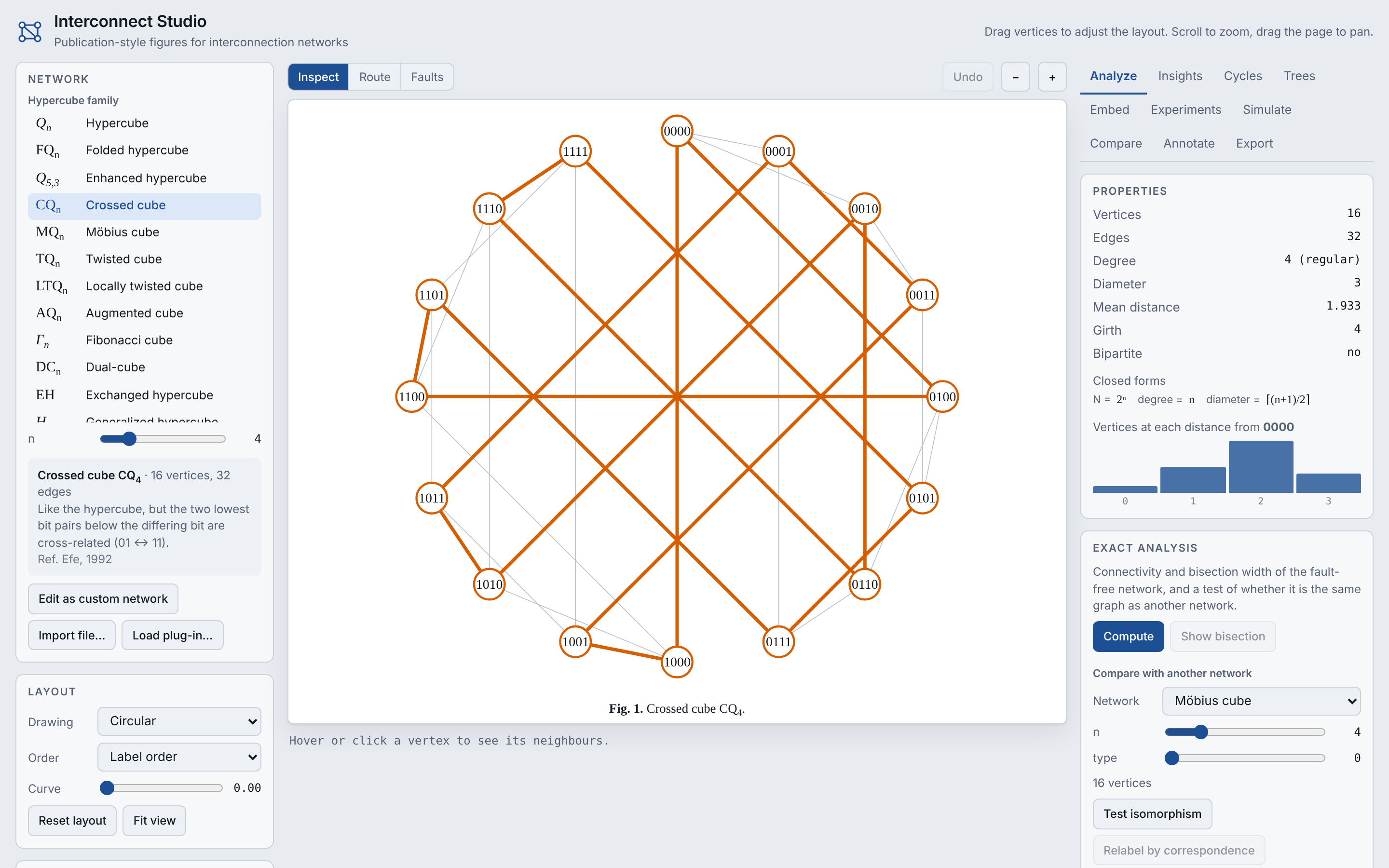}
\caption{The web interface with the crossed cube $\CQ_4$. The network library and layout controls are on the left, the figure with a Hamiltonian cycle in the centre, and computed properties and analysis tabs on the right.}
\label{fig:ui}
\end{figure}

\Cref{fig:arch} shows the organisation. The engine is a JavaScript module with no access to the document object model; it contains the graph model, the network registry and all algorithms. The \emph{Insight} module adds descriptive and critical analysis and its own charts on top of it. The web page \texttt{studio.html} bundles both with the user interface and runs longer analyses in background web workers so that the page stays responsive. The Node.js library exposes the engine directly. The command \isfig{} has two paths: \texttt{info}, \texttt{export} and \texttt{charts} run in Node.js, whereas \texttt{build} loads the web page in a headless Chrome-family browser and asks it to produce the files, so that batch output matches what a user would obtain interactively. \Cref{fig:ui} shows the interface.

\section{Network library and user-defined networks}
\label{sec:library}

\begin{figure}[t]
\centering
\includegraphics[width=\linewidth]{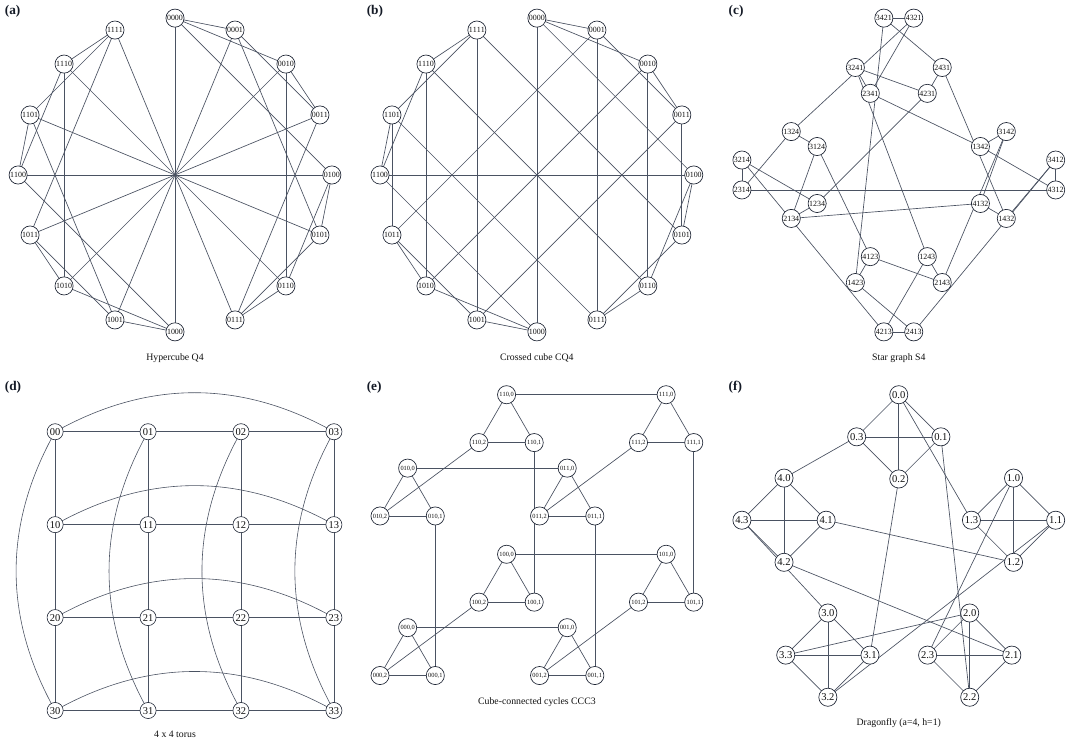}
\caption{Six built-in networks, produced as one panel figure by \isfig{}: (a)~$Q_4$, (b)~$\CQ_4$, (c)~star graph $S_4$, (d)~$4\times4$ torus, (e)~cube-connected cycles of dimension~3, (f)~dragonfly with $a=4$, $h=1$.}
\label{fig:families}
\end{figure}

A network is stored on the vertex set $\{0,\dots,N-1\}$ together with a \emph{kind} for every link (for cube-like networks, the dimension), vertex labels, and, where meaningful, binary words, coordinates or permutations. Kinds are used for routing order, for highlighting the links that differ from those of the hypercube, and in analyses of traffic by link type. The current engine accepts at most 5040 vertices (the size of the star and pancake graphs of order~7). \Cref{tab:families} lists the built-in families and \cref{fig:families} shows some of them.

\begin{table}[t]
\centering
\caption{The 34 built-in families.}
\label{tab:families}
\small
\begin{tabularx}{\linewidth}{@{}l c >{\raggedright\arraybackslash}X@{}}
\toprule
Group & No. & Families \\
\midrule
Hypercube-like & 12 & hypercube~\cite{saad1988topological}, folded~\cite{elamawy1991folded}, enhanced~\cite{tzeng1991enhanced}, crossed~\cite{efe1992crossed}, M\"obius~\cite{cull1995mobius}, twisted~\cite{hilbers1987twisted}, locally twisted~\cite{yang2005ltq}, augmented~\cite{choudum2002augmented}, Fibonacci~\cite{hsu1993fibonacci}, dual-cube~\cite{li2000dualcube}, exchanged~\cite{loh2005exchanged}, generalised hypercube~\cite{bhuyan1984generalized} \\
Cayley graphs & 3 & star, pancake~\cite{akers1989group}, bubble-sort \\
Meshes and tori & 2 & $k$-ary $n$-cube (torus)~\cite{dally1990kary}, mesh \\
Bounded degree & 6 & cube-connected cycles~\cite{preparata1981ccc}, butterfly, wrapped butterfly, de Bruijn, shuffle-exchange, Kautz \\
Data-centre & 2 & fat-tree~\cite{alfares2008fattree}, dragonfly~\cite{kim2008dragonfly} \\
Trees and others & 5 & complete binary tree, quadtree, generalised Petersen, ring, complete graph \\
Trivalent & 4 & 16 named cubic graphs, circular and M\"obius ladders, honeycomb torus, random cubic graphs \\
\bottomrule
\end{tabularx}
\end{table}

\subsection{Adding a network}

Four mechanisms extend the library. An \emph{edge list} can be typed or pasted. Files in DOT, GraphML, Matrix Market or edge-list form can be imported. A \emph{neighbour rule} defines a network on $N=2^n$ vertices, $n\le 10$, by an expression that gives the $i$-th neighbour of vertex $u$. The expression language has C-like operators and a few functions on bit strings, and it is parsed by the engine without using JavaScript's \texttt{eval}. For example, the rule

\begin{lstlisting}[language=C]
u ^ (1 << i) ^ ((i >= 2 && (u & 1)) ? (1 << (i - 1)) : 0)
\end{lstlisting}

\noindent defines the locally twisted cube; for $n=6$ it yields exactly the link set of the built-in $\LTQ_6$. Finally, a \emph{plug-in} is a JavaScript file that registers a generator with its parameters (\cref{lst:plugin}). A registered network behaves like a built-in one in layouts, metrics, fault experiments, searches, tables, exports and the command line. A plug-in is a program with the access rights of the page or user, so only trusted files should be loaded.

\begin{lstlisting}[language=js,caption={A plug-in defining the M\"obius ladder.},label=lst:plugin,float=t]
InterconnectStudio.registerNetwork({
  id: 'mobladder', name: 'Mobius ladder', group: 'My networks',
  params: [{ k: 'n', label: 'Half length n', min: 3, max: 64, def: 8, step: 1 }],
  size: function (p) { return 2 * p.n; },
  layouts: ['circular'],
  gen: function (p) {
    var N = 2 * p.n, edges = [], i;
    for (i = 0; i < N; i++) edges.push([i, (i + 1) % N, 0]);   // rim, kind 0
    for (i = 0; i < p.n; i++) edges.push([i, i + p.n, 1]);     // rungs, kind 1
    return { N: N, edges: edges, kinds: [{ name: 'rim' }, { name: 'rung' }] };
  }
});
\end{lstlisting}

\section{Analysis methods}
\label{sec:analysis}

\subsection{Distances, connectivity and disjoint paths}

Breadth-first search from every vertex gives the diameter, mean distance, girth and bipartiteness. Edge connectivity is computed by unit-capacity maximum flows from a fixed vertex, and vertex connectivity by Even's algorithm~\cite{even1975connectivity} on the vertex-split network. Both computations have a time budget; if it is exhausted, the value reached so far is reported as an upper bound. A set of node-disjoint paths between two vertices is obtained as a minimum-cost flow, which also minimises their total length.

\subsection{Bisection width}

For $N\le 24$ all balanced bipartitions are enumerated. Larger networks receive an upper bound from repeated passes of the Fiduccia--Mattheyses heuristic~\cite{fiduccia1982}. For $N\le 520$ the engine also computes the algebraic connectivity $\lambda_2$ of the Laplacian~\cite{fiedler1973} and uses the lower bound
\begin{equation}
  \mathrm{bw}(G)\;\ge\;\left\lceil \lambda_2\,\frac{\lfloor N/2\rfloor\,\lceil N/2\rceil}{N}\right\rceil .
\end{equation}
When the two bounds coincide, the value is certified exact although no exhaustive search was made. For $Q_6$, for instance, $\lambda_2=2$ gives $32$, which the heuristic attains.

\subsection{Fault analysis with symmetry reduction}
\label{sec:faults}

The worst-case effect of $f$ faults on a property requires, in principle, all $\binom{m}{f}$ fault sets, where $m$ counts the vertices, the links or both. The engine first searches for automorphisms by backtracking, guided by the distance profiles of vertices, and merges vertices and links into orbits of the group $\Gamma$ generated by the automorphisms found. It then enumerates only the sets described by the following elementary fact.

\begin{proposition}
Let $O_1,\dots,O_s$ be the orbits of $\Gamma\le\mathrm{Aut}(G)$ on the failable elements, let $r_i\in O_i$, and let
\[
 \mathcal{B}_i=\Bigl\{\{r_i\}\cup S \;:\; S\subseteq \bigl(\textstyle\bigcup_{j\ge i}O_j\bigr)\setminus\{r_i\},\ |S|=f-1\Bigr\}.
\]
Then every set $F$ of $f\ge1$ elements has an image $\gamma(F)$, $\gamma\in\Gamma$, in some $\mathcal{B}_i$. Hence the maximum over all $f$-sets of an automorphism-invariant quantity equals its maximum over $\mathcal{B}_1\cup\dots\cup\mathcal{B}_s$.
\end{proposition}
\begin{proof}
Let $i$ be the least index with $F\cap O_i\neq\emptyset$, let $x\in F\cap O_i$, and choose $\gamma\in\Gamma$ with $\gamma(x)=r_i$. Because $\gamma$ preserves orbits, all elements of $\gamma(F)\setminus\{r_i\}$ lie in $\bigcup_{j\ge i}O_j$.
\end{proof}

The statement holds for any subgroup of $\mathrm{Aut}(G)$; if the automorphism search stops early, the orbits are finer and the reduction weaker, but the result remains valid. For $Q_5$ and $f=4$ vertex faults, 4495 representative sets replace 35\,960.

The diameter of each faulty network is obtained by a bit-parallel breadth-first search from all vertices simultaneously. When the number of representative sets exceeds a limit, a guided local search is used instead, and its result is reported as a lower bound on the worst case. The same framework tests whether connectivity, Hamiltonicity, Hamiltonian connectivity or pancyclicity survives every fault set. The wide diameter is found by a bounded search over induced paths, which suffices because every family of disjoint paths can be shortcut into induced ones, the direct link between adjacent end vertices counting as one of them.

\subsection{Paths and cycles}
\label{sec:paths}

To find a path with a prescribed number of vertices between two given vertices, the engine alternates an exhaustive depth-first search, using only sound pruning rules (reachability, degrees and, in bipartite graphs, parity), with a rotation--extension heuristic in the style of P\'osa~\cite{posa1976}, giving both growing budgets. Exhaustion of the depth-first search is a proof that no path exists. Cycle lengths (pancyclicity, also through a given vertex or link), Hamiltonian connectivity and laceability are built on this primitive. Edge-disjoint Hamiltonian cycles in regular networks of degree at least four are sought by splitting the graph into 2-factors and merging the cycles of each factor by alternating-trail exchanges, with repeated backtracking as a fallback; the trivial upper bound $\lfloor\delta/2\rfloor$ is reported alongside.

\subsection{Eulerian circuits and trails}
\label{sec:euler}

A Hamiltonian cycle visits every vertex once, whereas an Eulerian circuit traverses every link once; a test packet sent along such a circuit, for instance, exercises every link exactly once. Unlike the searches of \cref{sec:paths}, this question is decided exactly and in time $O(N+|E|)$. Let $G'$ be the fault-free part of the network and, for each component $C$ of $G'$ that has a link, let $k_C$ be its number of vertices of odd degree. The links of $G'$ can be covered, each exactly once, by $\sum_C\max(1,k_C/2)$ trails and by no fewer. In particular, an Eulerian circuit exists if and only if the links form one component and no degree is odd~\cite{euler1736,hierholzer1873}.

To construct the trails, the engine joins the odd vertices of a component in pairs by virtual links, builds a circuit of the enlarged graph by Hierholzer's method and cuts it at the virtual links. No two pairs share a vertex, so two virtual links are never consecutive, and the cuts leave exactly $k_C/2$ non-empty trails. Their lengths can be very unequal. They are therefore balanced by exchanging the ends of two trails at a common vertex while this shortens the longer one. This keeps the number of trails but is a heuristic. A separate routine then confirms that every step is a fault-free link and that every such link is used once.

\begin{figure}[t]
\centering
\includegraphics[width=\linewidth]{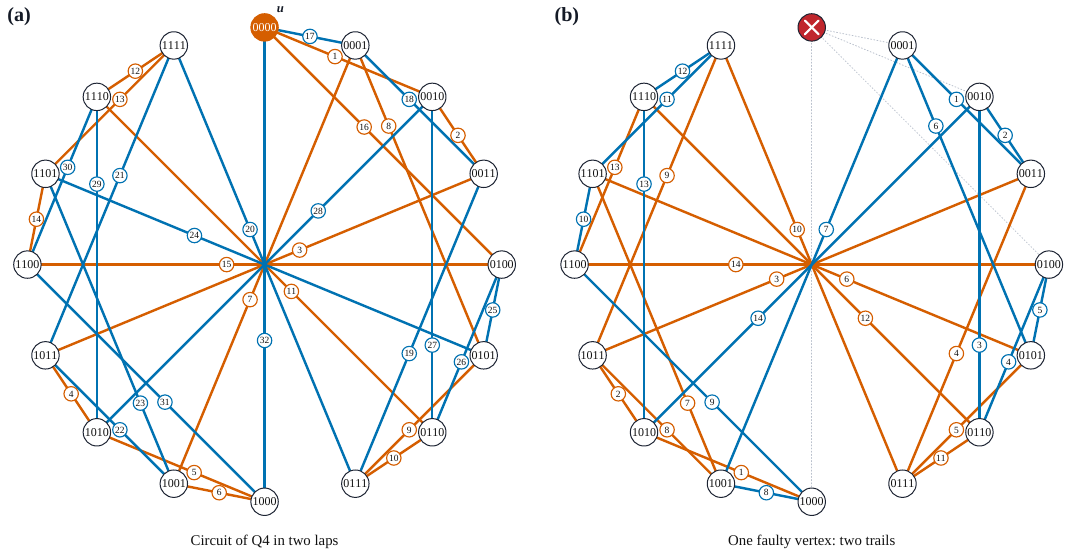}
\caption{Eulerian walks in $Q_4$, with links numbered in walking order. (a)~A circuit made of two Hamiltonian cycles: links 1--16 (orange) visit every vertex once, and so do links 17--32 (blue); $u$ marks the start. (b)~With vertex 0000 faulty, four vertices have odd degree and two trails are needed, here of 14 links each and numbered separately.}
\label{fig:euler}
\end{figure}

In a regular network of even degree for which a decomposition into Hamiltonian cycles is found, those cycles, walked one after another from a common vertex, form an Eulerian circuit in which every lap visits every vertex exactly once (\cref{fig:euler}a). For regular networks, the effect of one fault also follows from the count above.

\begin{proposition}\label{prop:euler}
Let $G$ be a connected $d$-regular graph on $N$ vertices, $d\ge2$, and let $H$ arise from $G$ by removing one link or one vertex, with $H$ connected. If $d$ is even, the links of $H$ form a single trail after a link is removed, and need $d/2$ trails after a vertex is removed. If $d$ is odd, $G$ itself needs $N/2$ trails, and $H$ needs $\max(1,N/2-1)$ after a link is removed and $\max(1,(N-1-d)/2)$ after a vertex is removed.
\end{proposition}
\begin{proof}
The degree of a vertex in $H$ is $d$ minus the number of removed links at it. For even $d$, the odd vertices of $H$ are therefore the two ends of the removed link, or the $d$ neighbours of the removed vertex. For odd $d$, all $N$ vertices of $G$ are odd; removing a link makes its two ends even, and removing a vertex deletes it and makes its $d$ neighbours even. A connected graph with $k$ odd vertices needs $\max(1,k/2)$ trails.
\end{proof}

The walks can be drawn with their links numbered in order, up to 200 links (\cref{fig:euler}). A paper description requests them by \texttt{"highlight": \{"eulerian": true\}}, programs call \texttt{Net.eulerian}, and \isfig{}~\texttt{info} reports whether a circuit exists.

\subsection{Independent spanning trees}

For the hypercube, crossed, M\"obius and locally twisted cubes, trees are generated by a uniform dimension rule. Let $D(v)$ be the set of dimensions used when $v$ is routed to the root by repeatedly correcting the highest differing bit. In tree $i$, $0\le i<n$, the parent of $v$ is its neighbour along dimension $i$ if $i\notin D(v)$, and otherwise its neighbour along the first member of $D(v)$ that follows $i$ in a cyclic order fixed for the family (decreasing for $Q_n$ and $\MQ_n$, increasing for $\LTQ_n$, and pair by pair from the top for $\CQ_n$). We do not prove the rule here, nor claim that the resulting trees are new; the framework verifies every set it returns, and \cref{sec:eval} reports exhaustive checks. For other networks, the existence of $k$ independent trees is encoded as a satisfiability problem and solved by a small conflict-driven solver in the spirit of~\cite{een2004minisat}, with an optional rotational symmetry to shrink the search and an optional bound on tree height. Users can also supply their own trees, as a parent table or a function, and have them verified.

\section{Routing, simulation, collectives and mapping}
\label{sec:comm}

\paragraph{Routing functions.} A routing algorithm is written as a JavaScript function. It returns either the next hop (\texttt{next}), optionally on one of eight virtual channels, or a whole path (\texttt{route}). For cube-like networks, dimension-order routing is three lines:

\begin{lstlisting}[language=js]
function next(u, t, net) {
  return net.flip(u, net.highest(u ^ t));
}
\end{lstlisting}

\noindent The engine runs the function for all ordered pairs, reports undelivered pairs, non-minimal routes and channel loads, and builds the channel dependency graph. An acyclic graph guarantees freedom from deadlock~\cite{dally1987deadlock}; a cycle is returned as a concrete witness of possible deadlock. Arbitrary routing code runs with the user's privileges, as plug-ins do.

\paragraph{Packet-level simulation.} In the simulation model each directed link carries one flit per cycle, packets of $L$ flits (four by default) wait in an unbounded queue before each link, a router adds a fixed delay per hop, and switching is virtual cut-through or store-and-forward. Routing is minimal adaptive by default, or follows the shortest-path or user-defined function. Synthetic patterns include uniform, random permutation, bit complement, bit reversal, transpose, shuffle and tornado. Alongside the measurements the engine reports a throughput figure $\lambda^\ast$, the reciprocal of the largest channel load per unit of injected traffic. For a fixed routing function this is a capacity bound. For adaptive routing it assumes that traffic divides equally among minimal next hops, so it is only an estimate.

\paragraph{Collective operations.} Broadcast and all-reduce schedules (for example binomial trees, independent spanning trees, Hamiltonian rings, recursive doubling and the halving--doubling method~\cite{rabenseifner2004}) are compared by the model $T=S\alpha+H\,t_{\mathrm{hop}}+C\,m/B$, where $S$ is the number of steps, $H$ the accumulated hop count, $C$ the message share crossing the busiest link, $m$ the message size, $B$ the link bandwidth and $\alpha$ the per-step latency.

\paragraph{Mapping and embedding.} An application's communication graph is placed on the network by a greedy construction followed by simulated annealing~\cite{kirkpatrick1983} that minimises traffic-weighted distance, a problem related to topology mapping~\cite{hoefler2011mapping}. The result is written as rankfiles, host files or an \texttt{mpi4py} script. Standard guest graphs (cycles, paths, meshes, tori, trees and hypercubes) can also be embedded, with dilation and congestion reported.

\section{Insight: explaining and stressing a network}
\label{sec:insight}

Metrics alone do not say why a network behaves as it does. The Insight module groups charts into three views. \emph{Describe} shows the distributions of degree, distance and eccentricity, the spread of shortest-path traffic over vertices and links (computed with Brandes' accumulation technique~\cite{brandes2001}) and a distance map. \emph{Explain} compares diameter and mean distance with the Moore bound~\cite{miller2013moore}, shows how neighbourhoods grow hop by hop and how parameters scale with size, and adds a short plain-language reading. \emph{Critical} lists cut vertices and bridges, ranks the elements whose loss hurts most, and plots degradation under three failure processes: random failures, best-connected-first attack, and an adversary that isolates the weakest vertex. Two live monitors animate the same analyses, one driving the packet simulator while the offered load is changed and one removing elements step by step.

\begin{figure}[t]
\centering
\begin{subfigure}{0.78\linewidth}
  \includegraphics[width=\linewidth]{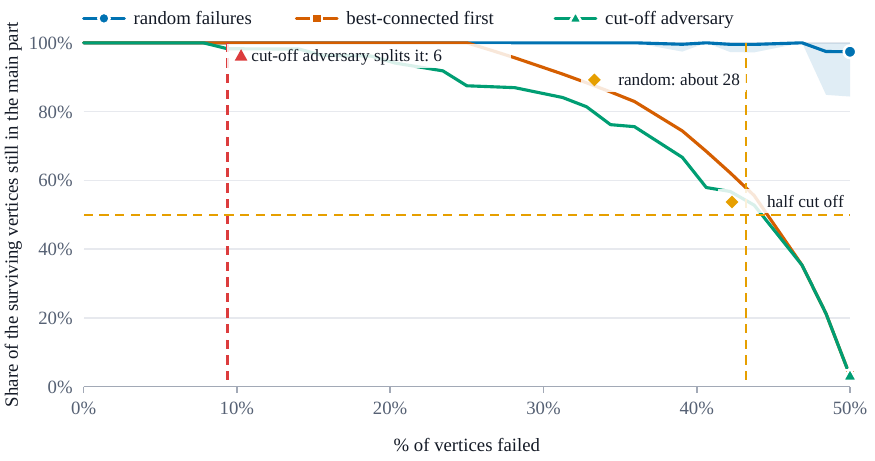}
  \caption{Hypercube $Q_6$.}
\end{subfigure}\\[4pt]
\begin{subfigure}{0.78\linewidth}
  \includegraphics[width=\linewidth]{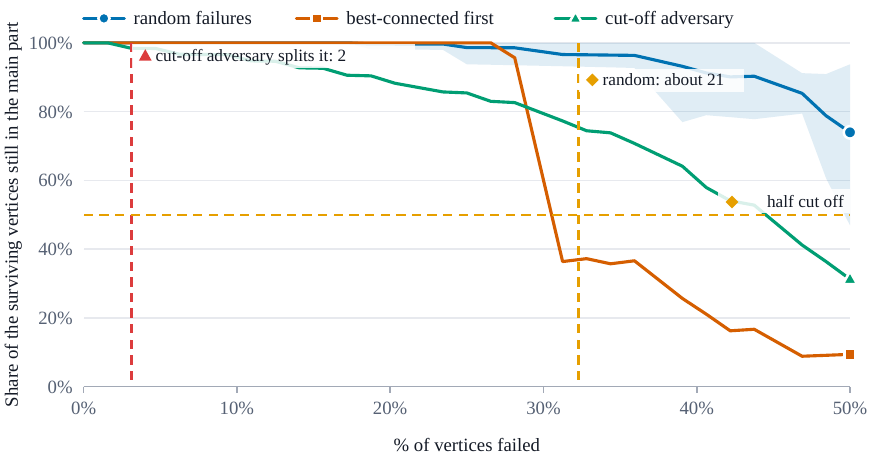}
  \caption{de Bruijn graph DB(2,6).}
\end{subfigure}
\caption{Share of the surviving vertices that remain in the largest connected part, as vertices fail at random, best-connected first, or under the cut-off adversary.}
\label{fig:attack}
\end{figure}

\Cref{fig:attack} shows how differently two 64-vertex networks degrade. The cut-off adversary first disconnects $Q_6$ after six vertex failures and the de Bruijn graph DB(2,6) after two, matching their connectivities. When the best-connected vertices are removed first, the largest connected part of DB(2,6) holds only 36\% of the survivors once 31\% of the vertices have failed. At the same point the figure for $Q_6$ is still 91\%, and it falls to a comparable value only near 47\%.

\section{From analysis to manuscript}
\label{sec:publish}

\begin{figure}[t]
\centering
\includegraphics[width=\linewidth]{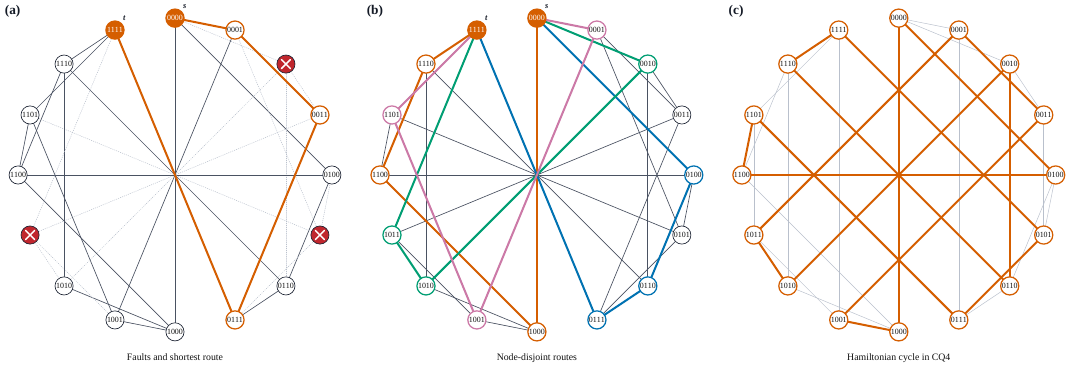}
\caption{Experiments on 16-vertex networks: (a)~a shortest route in $Q_4$ around three faulty vertices; (b)~four node-disjoint routes between antipodal vertices; (c)~a Hamiltonian cycle in $\CQ_4$.}
\label{fig:exp}
\end{figure}

A paper's figures, panel figures, comparison tables and charts are listed in one JSON file. The following fragment (\cref{lst:desc}) requests a three-panel figure of fault experiments; \cref{fig:exp} is its output.

\begin{lstlisting}[language=js,caption={Part of a paper description.},label=lst:desc,float=t]
{ "name": "fig-experiments", "columns": 3, "width": 181.9,
  "views": [
    { "network": "hypercube", "params": {"n": 4},
      "faults": { "vertices": ["0101"], "randomVertices": 2, "seed": 3 },
      "source": "0000", "target": "1111", "show": "short" },
    { "network": "hypercube", "params": {"n": 4},
      "source": "0000", "target": "1111", "show": "disjoint" },
    { "network": "crossed", "params": {"n": 4},
      "highlight": { "cycle": "hamiltonian" }, "fade": true } ],
  "formats": ["pdf"] }
\end{lstlisting}

\noindent The command \texttt{isfig build figures.json -o figures/} writes all requested files and a log, and exits with a non-zero status if any item fails, so it can be placed in a Makefile or a continuous-integration job. Figures are exported as SVG, PDF, EPS, TikZ, TIFF or PNG; the PDF writer embeds subsets of its fonts. Presets for IEEE, Elsevier, Springer and Nature produce a report on width, smallest lettering, line weights, fonts and resolution; these encode the framework's reading of the publishers' artwork guidance, which authors should confirm against current instructions. Comparison tables are written as \texttt{booktabs} \LaTeX, CSV and JSON, with bounds marked by $\le$ and $\ge$.

\section{Evaluation}
\label{sec:eval}

All results below were computed with version 1.2.0.

\subsection{Correctness}

\paragraph{Closed-form values.} Minimum and maximum degree, diameter and connectivity computed by the engine were compared with closed-form values from the literature over ranges of parameters for 22 of the 34 families, up to 5040 vertices. All 476 comparisons agreed. In three instances with 5040 vertices the connectivity computation stopped at its 20\,s budget, so the matching value is formally an upper bound.

\paragraph{Independent implementation.} A separate Python program built $Q_n$ and $\CQ_n$, $n=3,4,5$, directly from their definitions and enumerated all sets of $n-1$ faulty vertices. Its diameters and fault diameters coincide with those of the engine; the fault diameters are $4,5,6$ for $Q_n$ and $3,4,5$ for $\CQ_n$. For $n=4,5$ the latter agree with the expression $\lceil n/2\rceil+2$ reported for crossed cubes~\cite{chang2000crossed}. A second brute force, over all simple paths of the framework's own graphs, reproduced the wide diameter on 14 networks with at most 24 vertices.

\paragraph{Spanning-tree rule.} The dimension rule produced $n$ verified independent spanning trees from every root of $Q_n$ and $\CQ_n$ for $2\le n\le 9$, and of both M\"obius cubes and $\LTQ_n$ for $2\le n\le 8$: 3564 constructions without a failure.

\paragraph{Eulerian walks.} On 600 random graphs with 3 to 8 vertices and at most 14 links, two thirds of them with a faulty vertex or link, the number of trails returned by the engine equalled the minimum found by exhaustive search, and every walk passed the independent check. The check also passed on all 34 built-in families at their default sizes, both intact and with one vertex and one link faulty.

\paragraph{Known identity.} The isomorphism test returned an explicit correspondence between $Q_6$ and the 4-ary 3-cube $T(4,3)$, and the two networks give identical rows in \cref{tab:compare}.

The software also ships with its own test scripts for the engine, the plug-in mechanism, the Insight module and the Eulerian walks, which passed.

\subsection{Case study: 64-vertex networks}

\Cref{tab:compare} compares nine networks with 64 vertices. It shows the familiar trade-offs, for example that the folded and augmented cubes reduce diameter and increase bisection width by adding links. It also shows a distinction that a table of diameters hides: $\CQ_6$, $\MQ_6$ and $\LTQ_6$ have shorter mean distance than $Q_6$ with the same hardware, but spread uniform shortest-path traffic less evenly over their links.

\begin{table}[t]
\centering
\caption{Networks with 64 vertices. $\bar d$: mean distance; BW: bisection width; $\rho$: maximum over mean link load under uniform traffic split over shortest paths; $\lambda^\ast$: the load-based throughput estimate (flits per node per cycle). Entries marked $\ge$ are the largest value found by search; ranges give proven lower and heuristic upper bounds. MQ is the type-1 M\"obius cube.}
\label{tab:compare}
\small
\setlength{\tabcolsep}{4.5pt}
\begin{tabular}{@{}lrrrrrrrrrr@{}}
\toprule
Network & Links & Deg. & $D$ & $\bar d$ & Cost & $\kappa$ & BW & $D_f$ & $\rho$ & $\lambda^\ast$ \\
\midrule
$Q_6$      & 192 & 6    & 6 & 3.05 & 36 & 6  & 32    & $\ge 7$ & 1.00 & 1.97 \\
$\FQ_6$    & 224 & 7    & 3 & 2.44 & 21 & 7  & 64    & $\ge 4$ & 1.00 & 2.86 \\
$\CQ_6$    & 192 & 6    & 4 & 2.62 & 24 & 6  & 32    & $\ge 5$ & 1.19 & 1.92 \\
$\MQ_6$    & 192 & 6    & 4 & 2.50 & 24 & 6  & 32    & $\ge 5$ & 1.23 & 1.94 \\
$\LTQ_6$   & 192 & 6    & 5 & 2.66 & 30 & 6  & 32    & $\ge 6$ & 1.25 & 1.80 \\
$\AQ_6$    & 352 & 11   & 3 & 2.14 & 33 & 11 & 64    & $\ge 4$ & 1.30 & 3.94 \\
$T(4,3)$   & 192 & 6    & 6 & 3.05 & 36 & 6  & 32    & $\ge 7$ & 1.00 & 1.97 \\
CCC$_4$    &  96 & 3    & 8 & 4.70 & 24 & 3  & 5--8  & 10      & 1.30 & 0.49 \\
DB(2,6)    & 125 & 2--4 & 6 & 3.45 & 24 & 2  & 7--18 & 6       & 1.63 & 0.69 \\
\bottomrule
\end{tabular}
\end{table}

\subsection{Embedding and fault-tolerance properties}

\Cref{tab:research} reports, for five 32-vertex cube variants and the star graph $S_4$, results obtained with the research tools. Every positive entry is backed by a witness, and every worst-case diameter in the last column is exhaustive over the representative fault sets. For $Q_5$ the engine returns wide and fault diameter $n+1=6$, and for $\CQ_5$ it returns $\lceil n/2\rceil+2=5$ for both, in agreement with~\cite{saad1988topological,krishnamoorthy1987fault,chang2000crossed}. Each entry was computed in less than half a second on the machine described in \cref{sec:time}.

\begin{table}[t]
\centering
\caption{Embedding and fault-tolerance results. EDHC: edge-disjoint Hamiltonian cycles found (all attain $\lfloor\delta/2\rfloor$). IST: number and height of independent spanning trees, built by the dimension rule (r) or by satisfiability search (s). Cycles: lengths present. HC/HL: Hamiltonian-connected or -laceable. $D_w$: wide diameter. Last column: worst diameter with $\kappa-1$ faulty vertices, with the number of representative sets examined over the number of all sets.}
\label{tab:research}
\small
\setlength{\tabcolsep}{4pt}
\begin{tabular}{@{}lccllcc@{}}
\toprule
Network & EDHC & IST & Cycles & Paths & $D_w$ & Worst $D$ (examined/all) \\
\midrule
$Q_5$    & 2 & 5, $h{=}6$ (r) & even, 4--32 & HL & 6 & 6 (4495/35\,960) \\
$\FQ_5$  & 3 & 6, $h{=}6$ (s) & even, 4--32 & HL & 4 & 4 (31\,465/201\,376) \\
$\CQ_5$  & 2 & 5, $h{=}6$ (r) & all, 4--32  & HC & 5 & 5 (4950/35\,960) \\
$\MQ_5$  & 2 & 5, $h{=}6$ (r) & all, 4--32  & HC & 5 & 5 (10\,816/35\,960) \\
$\LTQ_5$ & 2 & 5, $h{=}6$ (r) & all, 4--32  & HC & 5 & 5 (4950/35\,960) \\
$S_4$    & 1 & 3, $h{=}9$ (s) & even, 6--24 & HL & 6 & 6 (23/276) \\
\bottomrule
\end{tabular}
\end{table}

\subsection{Eulerian walks and single faults}

\Cref{tab:euler} applies \cref{sec:euler} to the networks of \cref{tab:compare}. The five networks of degree~6 have an Eulerian circuit, which in each case was also built as three laps of 64 links. $\FQ_6$, $\AQ_6$ and CCC$_4$ have odd degree and need $N/2=32$ trails. DB(2,6), which is not regular, has two vertices of odd degree and hence a single trail between them. The last two columns were obtained by removing every link and every vertex in turn; for the regular networks they agree with \cref{prop:euler}.

\begin{table}[t]
\centering
\caption{Fewest trails that cover every link once, intact and after a single fault (a range gives the smallest and largest value over all choices of the faulty element). Lengths are those of the trails built for the intact network.}
\label{tab:euler}
\small
\begin{tabular}{@{}lrrrrcc@{}}
\toprule
 & & Odd & & Trail & \multicolumn{2}{c}{Trails if faulty} \\
\cmidrule(l){6-7}
Network & Deg. & vertices & Trails & lengths & link & vertex \\
\midrule
$Q_6$, $\CQ_6$, $\MQ_6$, $\LTQ_6$, $T(4,3)$ & 6 & 0 & 1 (circuit) & 192 & 1 & 3 \\
$\FQ_6$ & 7    & 64 & 32 & 6--8   & 31   & 28 \\
$\AQ_6$ & 11   & 64 & 32 & 10--12 & 31   & 26 \\
CCC$_4$ & 3    & 64 & 32 & 2--5   & 31   & 30 \\
DB(2,6) & 2--4 & 2  & 1  & 125    & 1--2 & 1--3 \\
\bottomrule
\end{tabular}
\end{table}

\subsection{Routing and deadlock}

\Cref{tab:routing} analyses the built-in shortest-path routing that always takes the lowest usable dimension. All 4032 pairs are delivered optimally in every case. The dependency graph is acyclic for $Q_6$ and the $8\times 8$ mesh, and cyclic for the torus, in line with the classical results~\cite{dally1987deadlock}. The same rule applied to $\CQ_6$ also produces a cycle: the familiar dimension-order argument does not carry over by itself. This says nothing about other routing functions for that network. Under minimal adaptive routing all five dependency graphs are cyclic.

\begin{table}[t]
\centering
\caption{Lowest-dimension-first shortest-path routing. Loads are numbers of routes per directed channel over all ordered pairs.}
\label{tab:routing}
\small
\begin{tabular}{@{}lrrlrr@{}}
\toprule
Network & Channels & Dependencies & Dependency graph & Max load & Mean load \\
\midrule
$Q_6$          & 384 &  960 & acyclic           &  32 & 32.0 \\
$\CQ_6$        & 384 & 1344 & cycle of length 5 &  32 & 27.5 \\
$8\times8$ mesh  & 224 &  388 & acyclic          & 128 & 96.0 \\
$8\times8$ torus & 256 &  512 & cycle of length 8 &  80 & 64.0 \\
DB(2,6)        & 250 &  580 & cycle of length 5 & 106 & 55.7 \\
\bottomrule
\end{tabular}
\end{table}

\subsection{Simulation}

\begin{figure}[t]
\centering
\begin{tikzpicture}
\begin{groupplot}[
  group style={group size=2 by 1,horizontal sep=14mm},
  width=0.49\linewidth,height=0.42\linewidth,
  xmin=0,xmax=3.2,grid=major,grid style={black!10},
  xlabel={offered load (flits/node/cycle)},
  label style={font=\footnotesize},tick label style={font=\footnotesize}]
\nextgroupplot[ylabel={mean latency (cycles)},ymin=0,ymax=60,
  legend to name=simlegend,legend columns=4,
  legend style={font=\footnotesize,draw=none,/tikz/every even column/.append style={column sep=4mm}}]
\addplot[blue!80!black,mark=*,mark size=1.3pt] table[x=offered,y=latency]{figures/sim-q6.dat};
\addplot[orange!90!black,mark=square*,mark size=1.3pt] table[x=offered,y=latency]{figures/sim-cq6.dat};
\addplot[green!55!black,mark=triangle*,mark size=1.6pt] table[x=offered,y=latency]{figures/sim-fq6.dat};
\addplot[purple,mark=diamond*,mark size=1.6pt] table[x=offered,y=latency]{figures/sim-torus.dat};
\legend{$Q_6$,$\CQ_6$,$\FQ_6$,$8\times8$ torus}
\nextgroupplot[ylabel={accepted load},ymin=0,ymax=3]
\addplot[blue!80!black,mark=*,mark size=1.3pt] table[x=offered,y=accepted]{figures/sim-q6.dat};
\addplot[orange!90!black,mark=square*,mark size=1.3pt] table[x=offered,y=accepted]{figures/sim-cq6.dat};
\addplot[green!55!black,mark=triangle*,mark size=1.6pt] table[x=offered,y=accepted]{figures/sim-fq6.dat};
\addplot[purple,mark=diamond*,mark size=1.6pt] table[x=offered,y=accepted]{figures/sim-torus.dat};
\end{groupplot}
\end{tikzpicture}
\\[2pt]\ref{simlegend}
\caption{Packet-level simulation under uniform traffic (seed 7). Latency values above 60 cycles, which occur beyond saturation, are cut off.}
\label{fig:sim}
\end{figure}
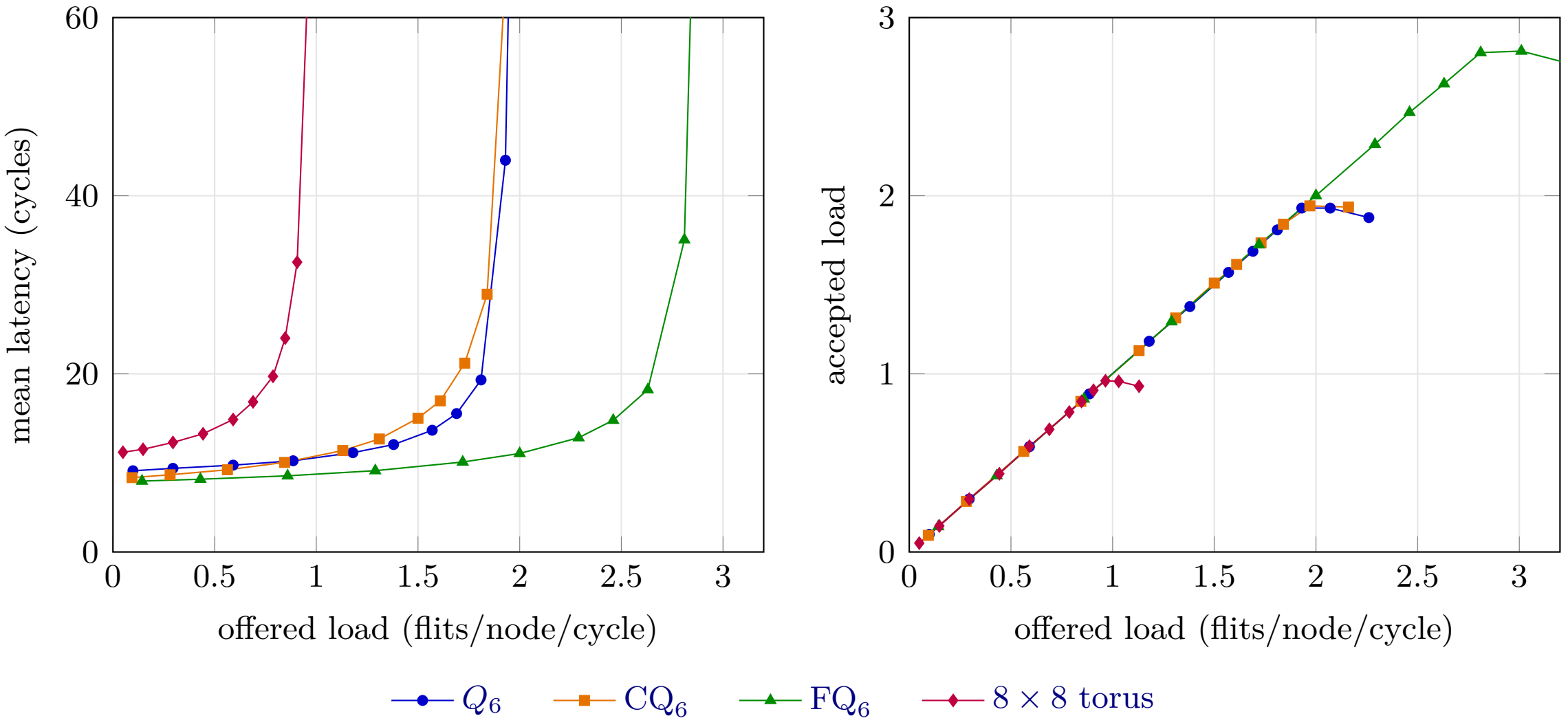

\Cref{fig:sim} shows latency and accepted traffic under uniform traffic with minimal adaptive routing and four-flit packets. The measured zero-load latency and the onset of saturation follow the ordering expected from mean distance and number of links. The largest accepted loads for $Q_6$, $\CQ_6$, $\FQ_6$ and the torus are 1.93, 1.94, 2.81 and 0.96 flits per node per cycle, against estimates $\lambda^\ast$ of 1.97, 1.88, 2.86 and 0.98. The value for $\CQ_6$ exceeds its estimate, as is possible under adaptive routing (\cref{sec:comm}).

\subsection{Running time}
\label{sec:time}

\Cref{tab:time} gives times measured with the Node.js library on a virtual machine with two Intel Xeon cores at 2.3\,GHz and 7\,GB of memory (Node.js 22.24.0). Construction, metrics and description remain interactive up to the size limit. The Eulerian column covers building and checking the walk; all five networks have even degree. For $Q_{11}$, where 1024 trails must be built, balanced (10 to 12 links each) and checked, the time is 35\,ms. Exact connectivity is the costliest of the listed operations and reaches its budget for the two largest networks.

\begin{table}[t]
\centering
\caption{Running time in milliseconds (median of three runs; connectivity was run once with a nominal budget of 8\,s, which the largest cases exceed). $^\dagger$Budget reached, so $\kappa$ is reported as an upper bound. $^\ddagger$Distances and loads estimated from 700 sampled sources.}
\label{tab:time}
\small
\begin{tabular}{@{}lrrrrrrr@{}}
\toprule
Network & $N$ & Links & Construction & Metrics & Connectivity & Describe & Eulerian \\
\midrule
$Q_6$    &   64 &    192 & 0.2 & 0.1 &        15 & 4 & 0.1 \\
$Q_8$    &  256 &   1024 & 2.6 & 1.5 &       133 & 7 & 0.7 \\
$Q_{10}$ & 1024 &   5120 & 2.5 & 22  &      4328 & 105 & 3.2 \\
$Q_{12}$ & 4096 & 24\,576 & 11 & 402 & 11\,665$^\dagger$ & 543$^\ddagger$ & 6.9 \\
$S_7$    & 5040 & 15\,120 & 23 & 691 & 10\,659$^\dagger$ & 391$^\ddagger$ & 4.6 \\
\bottomrule
\end{tabular}
\end{table}

\section{Limitations}
\label{sec:limits}

\begin{itemize}
  \item \textbf{Size.} Networks are limited to 5040 vertices (1024 for neighbour rules); the packet simulator handles 2048 and the live traffic monitor 1536.
  \item \textbf{Exactness.} Connectivity, bisection width, fault diameter, cycle search and spanning-tree search are subject to budgets. A bound or an \emph{unknown} answer is not a proof.
  \item \textbf{Eulerian walks.} Links are treated as undirected, the balancing of trail lengths is heuristic, and shortest closed walks that may repeat links, as in the Chinese postman problem~\cite{edmonds1973postman}, are not computed. (If the two directions of each link are counted separately, a closed walk using each once exists in every connected network.)
  \item \textbf{Sampling.} In the Insight views, distance-based failure curves use at most 40 source vertices, and distance distributions and traffic loads are sampled above 1600 vertices; cut vertices, bridges, degrees and component sizes remain exact.
  \item \textbf{Simulation model.} Queues are unbounded and router resources are not modelled in detail, so the simulator cannot exhibit buffer-induced deadlock and should not replace a cycle-accurate tool.
  \item \textbf{Scope of validation.} The comparisons of \cref{sec:eval} cover selected properties and sizes. They do not validate every function, and computational checks on finite instances are not proofs for general $n$.
  \item \textbf{Trust.} Plug-ins and routing functions are unrestricted programs.
  \item \textbf{Dependencies.} Batch figure generation requires an installed Chrome, Chromium or Edge browser.
\end{itemize}

\section{Availability and reproducibility}
\label{sec:avail}

\IS{} requires Node.js 16 or newer for the library and command line; the web application is the single file \texttt{lib/studio.html}. \fillin{Software availability and licence: The software, Interconnect Studio, is publicly available at GitHub: \hyperlink{}{ https://github.com/aymentakiselmi/interconnect-studio}. It is distributed under the MIT License, an open-source licence that permits use, modification, distribution, and commercial use, subject to the licence terms.} The ancillary files of this paper contain the description file for its network figures and failure charts, and the scripts and programs behind the checks and measurements of \cref{sec:eval}.

\section{Conclusion and future work}
\label{sec:concl}

We described \IS{}, a framework that joins the construction, analysis, stress testing and illustration of interconnection networks around one engine. Its emphasis on checked witnesses, explicit bounds and scripted figure generation is meant to make exploratory results easier to trust and to reproduce. Natural directions for further work, stated here as plans rather than existing features, are larger instances through compiled kernels, a simulator with finite buffers and virtual-channel flow control, shortest closed walks over all links of networks that have no Eulerian circuit, and a wider set of automated checks against published theorems.

\bibliographystyle{unsrtnat}
\bibliography{references}

@misc{besta2021evalnet,
  author = {Besta, Maciej and Iff, Patrick and Schneider, Marcel and Blach, Nils and Maissen, Alessandro and Di Girolamo, Salvatore and Domke, Jens and Krattenmacher, Jascha and Lakhotia, Kartik and Monroe, Laura and Petrini, Fabrizio and Gerstenberger, Robert and Hoefler, Torsten},
  title = {{EvalNet}: A Practical Toolchain for Generation and Analysis of Extreme-Scale Interconnects},
  year = {2021},
  eprint = {2105.12663},
  archivePrefix = {arXiv},
  note = {arXiv:2105.12663}
}

@inproceedings{jyothi2016topobench,
  author = {Jyothi, Sangeetha Abdu and Singla, Ankit and Godfrey, P. Brighten and Kolla, Alexandra},
  title = {Measuring and Understanding Throughput of Network Topologies},
  booktitle = {Proceedings of the International Conference for High Performance Computing, Networking, Storage and Analysis (SC)},
  year = {2016},
  note = {arXiv:1402.2531}
}

@inproceedings{jiang2013booksim,
  author = {Jiang, Nan and Becker, Daniel U. and Michelogiannakis, George and Balfour, James and Towles, Brian and Shaw, David E. and Kim, John and Dally, William J.},
  title = {A Detailed and Flexible Cycle-Accurate Network-on-Chip Simulator},
  booktitle = {IEEE International Symposium on Performance Analysis of Systems and Software (ISPASS)},
  pages = {86--96},
  year = {2013},
  doi = {10.1109/ISPASS.2013.6557149}
}

@article{casanova2014simgrid,
  author = {Casanova, Henri and Giersch, Arnaud and Legrand, Arnaud and Quinson, Martin and Suter, Fr{\'e}d{\'e}ric},
  title = {Versatile, Scalable, and Accurate Simulation of Distributed Applications and Platforms},
  journal = {Journal of Parallel and Distributed Computing},
  volume = {74},
  number = {10},
  pages = {2899--2917},
  year = {2014}
}

@misc{dietz_netwires,
  author = {Dietz, Hank},
  title = {{NetWires}},
  howpublished = {\url{http://aggregate.org/NETWIRES/}},
  note = {Web tool, accessed December 2026}
}

@inproceedings{hagberg2008networkx,
  author = {Hagberg, Aric A. and Schult, Daniel A. and Swart, Pieter J.},
  title = {Exploring Network Structure, Dynamics, and Function using {NetworkX}},
  booktitle = {Proceedings of the 7th Python in Science Conference (SciPy)},
  pages = {11--15},
  year = {2008}
}

@misc{sagemath,
  author = {{The Sage Developers}},
  title = {{SageMath}, the {Sage} Mathematics Software System},
  howpublished = {\url{https://www.sagemath.org}}
}

@inproceedings{bastian2009gephi,
  author = {Bastian, Mathieu and Heymann, Sebastien and Jacomy, Mathieu},
  title = {Gephi: An Open Source Software for Exploring and Manipulating Networks},
  booktitle = {Proceedings of the International AAAI Conference on Web and Social Media (ICWSM)},
  year = {2009}
}

@inproceedings{ellson2002graphviz,
  author = {Ellson, John and Gansner, Emden and Koutsofios, Lefteris and North, Stephen C. and Woodhull, Gordon},
  title = {Graphviz --- Open Source Graph Drawing Tools},
  booktitle = {Graph Drawing (GD 2001)},
  series = {Lecture Notes in Computer Science},
  volume = {2265},
  pages = {483--484},
  publisher = {Springer},
  year = {2002}
}

@inproceedings{hoefler2011mapping,
  author = {Hoefler, Torsten and Snir, Marc},
  title = {Generic Topology Mapping Strategies for Large-Scale Parallel Architectures},
  booktitle = {Proceedings of the International Conference on Supercomputing (ICS)},
  pages = {75--84},
  year = {2011}
}

@article{saad1988topological,
  author = {Saad, Youcef and Schultz, Martin H.},
  title = {Topological Properties of Hypercubes},
  journal = {IEEE Transactions on Computers},
  volume = {37},
  number = {7},
  pages = {867--872},
  year = {1988}
}

@article{elamawy1991folded,
  author = {El-Amawy, Ahmed and Latifi, Shahram},
  title = {Properties and Performance of Folded Hypercubes},
  journal = {IEEE Transactions on Parallel and Distributed Systems},
  volume = {2},
  number = {1},
  pages = {31--42},
  year = {1991}
}

@article{tzeng1991enhanced,
  author = {Tzeng, Nian-Feng and Wei, Sizheng},
  title = {Enhanced Hypercubes},
  journal = {IEEE Transactions on Computers},
  volume = {40},
  number = {3},
  pages = {284--294},
  year = {1991}
}

@article{efe1992crossed,
  author = {Efe, Kemal},
  title = {The Crossed Cube Architecture for Parallel Computation},
  journal = {IEEE Transactions on Parallel and Distributed Systems},
  volume = {3},
  number = {5},
  pages = {513--524},
  year = {1992}
}

@article{cull1995mobius,
  author = {Cull, Paul and Larson, Shawn M.},
  title = {The {M{\"o}bius} Cubes},
  journal = {IEEE Transactions on Computers},
  volume = {44},
  number = {5},
  pages = {647--659},
  year = {1995}
}

@inproceedings{hilbers1987twisted,
  author = {Hilbers, Peter A. J. and Koopman, Marion R. J. and van de Snepscheut, Jan L. A.},
  title = {The Twisted Cube},
  booktitle = {PARLE Parallel Architectures and Languages Europe},
  series = {Lecture Notes in Computer Science},
  volume = {258},
  pages = {152--159},
  publisher = {Springer},
  year = {1987}
}

@article{yang2005ltq,
  author = {Yang, Xiaofan and Evans, David J. and Megson, Graham M.},
  title = {The Locally Twisted Cubes},
  journal = {International Journal of Computer Mathematics},
  volume = {82},
  number = {4},
  pages = {401--413},
  year = {2005}
}

@article{choudum2002augmented,
  author = {Choudum, S. A. and Sunitha, V.},
  title = {Augmented Cubes},
  journal = {Networks},
  volume = {40},
  number = {2},
  pages = {71--84},
  year = {2002}
}

@article{hsu1993fibonacci,
  author = {Hsu, Wen-Jing},
  title = {Fibonacci Cubes --- A New Interconnection Topology},
  journal = {IEEE Transactions on Parallel and Distributed Systems},
  volume = {4},
  number = {1},
  pages = {3--12},
  year = {1993}
}

@inproceedings{li2000dualcube,
  author = {Li, Yamin and Peng, Shietung},
  title = {Dual-cubes: A New Interconnection Network for High Performance Computer Clusters},
  booktitle = {Proceedings of the 2000 International Computer Symposium, Workshop on Computer Architecture},
  pages = {51--57},
  year = {2000}
}

@article{loh2005exchanged,
  author = {Loh, Peter K. K. and Hsu, Wen Jing and Pan, Yi},
  title = {The Exchanged Hypercube},
  journal = {IEEE Transactions on Parallel and Distributed Systems},
  volume = {16},
  number = {9},
  pages = {866--874},
  year = {2005}
}

@article{bhuyan1984generalized,
  author = {Bhuyan, Laxmi N. and Agrawal, Dharma P.},
  title = {Generalized Hypercube and Hyperbus Structures for a Computer Network},
  journal = {IEEE Transactions on Computers},
  volume = {33},
  number = {4},
  pages = {323--333},
  year = {1984}
}

@article{akers1989group,
  author = {Akers, Sheldon B. and Krishnamurthy, Balakrishnan},
  title = {A Group-Theoretic Model for Symmetric Interconnection Networks},
  journal = {IEEE Transactions on Computers},
  volume = {38},
  number = {4},
  pages = {555--566},
  year = {1989}
}

@article{preparata1981ccc,
  author = {Preparata, Franco P. and Vuillemin, Jean},
  title = {The Cube-Connected Cycles: A Versatile Network for Parallel Computation},
  journal = {Communications of the ACM},
  volume = {24},
  number = {5},
  pages = {300--309},
  year = {1981}
}

@article{dally1990kary,
  author = {Dally, William J.},
  title = {Performance Analysis of $k$-ary $n$-cube Interconnection Networks},
  journal = {IEEE Transactions on Computers},
  volume = {39},
  number = {6},
  pages = {775--785},
  year = {1990}
}

@inproceedings{alfares2008fattree,
  author = {Al-Fares, Mohammad and Loukissas, Alexander and Vahdat, Amin},
  title = {A Scalable, Commodity Data Center Network Architecture},
  booktitle = {Proceedings of the ACM SIGCOMM Conference},
  pages = {63--74},
  year = {2008}
}

@inproceedings{kim2008dragonfly,
  author = {Kim, John and Dally, William J. and Scott, Steve and Abts, Dennis},
  title = {Technology-Driven, Highly-Scalable Dragonfly Topology},
  booktitle = {Proceedings of the 35th International Symposium on Computer Architecture (ISCA)},
  pages = {77--88},
  year = {2008}
}

@article{krishnamoorthy1987fault,
  author = {Krishnamoorthy, M. S. and Krishnamurthy, B.},
  title = {Fault Diameter of Interconnection Networks},
  journal = {Computers \& Mathematics with Applications},
  volume = {13},
  number = {5--6},
  pages = {577--582},
  year = {1987}
}

@article{chang2000crossed,
  author = {Chang, Chien-Ping and Sung, Ting-Yi and Hsu, Lih-Hsing},
  title = {Edge Congestion and Topological Properties of Crossed Cubes},
  journal = {IEEE Transactions on Parallel and Distributed Systems},
  volume = {11},
  number = {1},
  pages = {64--80},
  year = {2000},
  doi = {10.1109/71.824643}
}

@article{itai1988multitree,
  author = {Itai, Alon and Rodeh, Michael},
  title = {The Multi-Tree Approach to Reliability in Distributed Networks},
  journal = {Information and Computation},
  volume = {79},
  number = {1},
  pages = {43--59},
  year = {1988}
}

@article{even1975connectivity,
  author = {Even, Shimon},
  title = {An Algorithm for Determining Whether the Connectivity of a Graph is at Least $k$},
  journal = {SIAM Journal on Computing},
  volume = {4},
  number = {3},
  pages = {393--396},
  year = {1975}
}

@inproceedings{fiduccia1982,
  author = {Fiduccia, Charles M. and Mattheyses, Robert M.},
  title = {A Linear-Time Heuristic for Improving Network Partitions},
  booktitle = {Proceedings of the 19th Design Automation Conference (DAC)},
  pages = {175--181},
  year = {1982}
}

@article{fiedler1973,
  author = {Fiedler, Miroslav},
  title = {Algebraic Connectivity of Graphs},
  journal = {Czechoslovak Mathematical Journal},
  volume = {23},
  number = {2},
  pages = {298--305},
  year = {1973}
}

@article{posa1976,
  author = {P{\'o}sa, L.},
  title = {Hamiltonian Circuits in Random Graphs},
  journal = {Discrete Mathematics},
  volume = {14},
  number = {4},
  pages = {359--364},
  year = {1976}
}

@inproceedings{een2004minisat,
  author = {E{\'e}n, Niklas and S{\"o}rensson, Niklas},
  title = {An Extensible {SAT}-solver},
  booktitle = {Theory and Applications of Satisfiability Testing (SAT 2003)},
  series = {Lecture Notes in Computer Science},
  volume = {2919},
  pages = {502--518},
  publisher = {Springer},
  year = {2004}
}

@article{dally1987deadlock,
  author = {Dally, William J. and Seitz, Charles L.},
  title = {Deadlock-Free Message Routing in Multiprocessor Interconnection Networks},
  journal = {IEEE Transactions on Computers},
  volume = {36},
  number = {5},
  pages = {547--553},
  year = {1987}
}

@article{kirkpatrick1983,
  author = {Kirkpatrick, S. and Gelatt, C. D. and Vecchi, M. P.},
  title = {Optimization by Simulated Annealing},
  journal = {Science},
  volume = {220},
  number = {4598},
  pages = {671--680},
  year = {1983}
}

@inproceedings{rabenseifner2004,
  author = {Rabenseifner, Rolf},
  title = {Optimization of Collective Reduction Operations},
  booktitle = {Computational Science --- ICCS 2004},
  series = {Lecture Notes in Computer Science},
  volume = {3036},
  pages = {1--9},
  publisher = {Springer},
  year = {2004}
}

@article{brandes2001,
  author = {Brandes, Ulrik},
  title = {A Faster Algorithm for Betweenness Centrality},
  journal = {Journal of Mathematical Sociology},
  volume = {25},
  number = {2},
  pages = {163--177},
  year = {2001}
}

@article{miller2013moore,
  author = {Miller, Mirka and {\v{S}}ir{\'a}{\v{n}}, Jozef},
  title = {Moore Graphs and Beyond: A Survey of the Degree/Diameter Problem},
  journal = {Electronic Journal of Combinatorics},
  note = {Dynamic Survey DS14, 2nd edition},
  year = {2013}
}

@article{euler1736,
  author = {Euler, Leonhard},
  title = {Solutio problematis ad geometriam situs pertinentis},
  journal = {Commentarii Academiae Scientiarum Imperialis Petropolitanae},
  volume = {8},
  pages = {128--140},
  year = {1741},
  note = {Presented in 1736}
}

@article{hierholzer1873,
  author = {Hierholzer, Carl},
  title = {{\"U}ber die {M}{\"o}glichkeit, einen {L}inienzug ohne {W}iederholung und ohne {U}nterbrechung zu umfahren},
  journal = {Mathematische Annalen},
  volume = {6},
  number = {1},
  pages = {30--32},
  year = {1873}
}

@article{edmonds1973postman,
  author = {Edmonds, Jack and Johnson, Ellis L.},
  title = {Matching, {E}uler Tours and the {C}hinese Postman},
  journal = {Mathematical Programming},
  volume = {5},
  number = {1},
  pages = {88--124},
  year = {1973}
}

\end{document}